\documentclass[conference]{IEEEtran}
\IEEEoverridecommandlockouts 
\usepackage{array}
\newcolumntype{P}[1]{>{\centering\arraybackslash}p{#1}}

\usepackage{graphicx} 
\graphicspath{{./figs/}}

\usepackage{subcaption}
\usepackage{amsmath, amssymb, amsfonts}
\usepackage{color}
\usepackage{mathtools}
\usepackage{cite}

\usepackage{algorithm}
\usepackage{algorithmic}
\usepackage{float}
\usepackage{url} 
\usepackage[acronym]{glossaries}
\newacronym{tx}{Tx}{transmit}
\newacronym{rx}{Rx}{receiver}
\newacronym{mimo}{MIMO}{multiple-input multiple-output}
\newacronym{siso}{SISO}{single-input single-output}
\newacronym{simo}{SIMO}{single-input multiple-output}
\newacronym{fir}{FIR}{finite impulse response}

\newacronym{mumimo}{MU-MIMO}{multi-user MIMO}
\newacronym{ula}{ULA}{uniform linear array}
\newacronym{ura}{URA}{uniform rectangular array}

\newacronym{fista}{FISTA}{Fast Iterative Shrinkage-Thresholding Algorithm}
\newacronym{pg}{PG}{projected gradient}
\newacronym{apg}{APG}{accelerated PG}
\newacronym{am}{AM}{alternating minimization}
\newacronym{rcs}{RCS}{radar cross-section}
\newacronym{isac}{ISAC}{integrated sensing and communication}
\newacronym{psl}{PSL}{peak sidelobe level}
\newacronym{isl}{ISL}{integrated sidelobe level}

\newacronym{bpm}{BPM}{beampattern matching}
\newacronym{svd}{SVD}{singular value decomposition}

\newacronym{snr}{SNR}{signal-to-noise ratio}
\newacronym{sinr}{SINR}{signal-to-interference-plus-noise ratio}

\newacronym{mui}{MUI}{multi-user interference}
\newacronym{pa}{PA}{power amplifier}
\newacronym{rf}{RF}{radio-frequency}
\newacronym{par}{PAPR}{peak-to-average-power-ratio}
\newacronym{cm}{CM}{constant-modulus}
\newacronym{qpsk}{QPSK}{quadrature phase shift keying}

\newacronym{mse}{MSE}{mean square error}
\newacronym{wmse}{MSE}{weighted mean square error}

\newacronym{ls}{LS}{least squares}
\newacronym{wls}{WLS}{weighted least squares}

\newacronym{mmse}{MMSE}{minimum mean square error}
\newacronym{zf}{ZF}{zero-forcing}
\newacronym{ser}{SER}{symbol error rate}
\newacronym{mf}{MF}{matched filter}

\newacronym{mrt}{MRT}{maximum ratio transmission}

\newacronym{bs}{BS}{base station}
\newacronym{los}{LoS}{line-of-sight}
\newacronym{dac}{DAC}{digital-to-analog converter}
\newacronym{sdp}{SDP}{semidefinite programming problem}

\newacronym{qsdp}{QSDP}{quadratic semidefinite programming problem}
\newacronym{wf}{WF}{Wiener filter}
\newacronym{csi}{CSI}{channel state information}
\newacronym{qam}{QAM}{quadrature amplitude modulation}
\newacronym{doa}{DOA}{direction-of-arrival}
\newacronym{crb}{CRB}{Cramer-Rao Bound}
\newacronym{lfm}{LFM}{linear frequency modulation}
\newacronym{sdr}{SDR}{semi-definite relaxation}

\newacronym{ismr}{ISMR}{integrated sidelobe to mainlobe ratio}

\newacronym{tdd}{TDD}{time-division-duplex}
\newacronym{dft}{DFT}{discrete Fourier transform}
\newacronym{apes}{APES}{amplitude and phase estimation}
\newacronym{sir}{SIR}{signal-to-interference ratio}
\newacronym{is}{IS}{interference suppression}
\newacronym{nmse}{NMSE}{normalized mean-square-error}
\newacronym{mvdr}{MVDR}{minimum variance distortionless response}

\newacronym{altmin}{AltMin}{alternating minimization}

\newacronym{gla}{GLA}{Griffin-Lim algorithm}
\newacronym{kl}{KL}{Kurdyka-\L{}ojasiewicz}

\newacronym{mmpar}{MMPAR}{minimum mainlobe power allocation ratio}

\newacronym{cf}{CF}{closed-form}
\newacronym{fumls}{FUMLS}{fast unit-modulus least squares}

\newcommand{\argmin}{\arg\, \min}

\newcommand\figWidth{6} 

\newtheorem{theorem}{Theorem}

\newlength\myindent
\newlength\myindentt
\usepackage{tikz}

\newcommand\copyrighttext{%
  \footnotesize \textcopyright\ 2026 IEEE. Personal use of this material is permitted. Permission from IEEE must be obtained for all other uses, in any current or future media, including reprinting/republishing this material for advertising or promotional purposes, creating new collective works, for resale or redistribution to servers or lists, or reuse of any copyrighted component of this work in other works.}

\newcommand\copyrightnotice{%
\begin{tikzpicture}[remember picture,overlay]
\node[anchor=south,yshift=5pt] at (current page.south) {\fbox{\parbox{\dimexpr0.90\textwidth-\fboxsep-\fboxrule\relax}{\copyrighttext}}};
\end{tikzpicture}%
}

\begin{document}


\title{Constant-Modulus Phased-Array Transmit Beamformer Design for Beampattern Matching
\thanks{This work was supported by the Federal Ministry of Research, Technology and Space (BMFTR, Germany) in the “Souverän. Digital. Vernetzt.” programme, joint projects xG-RIC (grant numbers: 16KIS2429K and 16KIS2434) and SENSATION (grant number: 16KIS2526). 
}
}

\author{\IEEEauthorblockN{Berkan~Kilic\IEEEauthorrefmark{1}, Kenan Turbic\IEEEauthorrefmark{1}, S\l{}awomir Sta\'nczak\IEEEauthorrefmark{1}\IEEEauthorrefmark{2}} 
	\IEEEauthorblockA{\IEEEauthorrefmark{1}
            Fraunhofer Heinrich Hertz Institute (HHI),
            Berlin, Germany \\
        }
        \IEEEauthorblockA{\IEEEauthorrefmark{2}
            Technische Universit{\"a}t Berlin, Germany \\
            \{berkan.kilic, kenan.turbic, slawomir.stanczak\}@hhi.fraunhofer.de
        }
}

\maketitle

\begin{abstract}
We address constant-modulus \gls{tx} beamformer design for magnitude-only \acrlong{bpm} in phased-array radar and wireless communication systems.
The magnitude-only objective is motivated by the fact that the beampattern synthesis performance depends on the spatial power distribution rather than the phases of the radiated field.
The constant-modulus constraint arises in most practical phased-array architectures that implement the \gls{tx} beamformer using phase shifters.
Together, these features render the problem highly non-convex.
Despite the non-convexity, we propose, to the best of our knowledge, the first algorithm whose whole generated sequence provably converges to a critical point of this problem.
Numerical results show that the proposed method significantly outperforms a phase-aligned phased-array method in terms of power concentration toward the desired mainlobe regions, while achieving performance close to that of a fully digital \acrlong{mimo} benchmark.
\end{abstract}

\copyrightnotice

\glsresetall 

\section{Introduction}
\label{Sec:Intro}

Beampattern synthesis is a fundamental problem in radar and wireless communication systems.
In the context of \gls{tx} beampattern synthesis, the goal is to concentrate available power toward angular regions of interest by appropriately shaping the spatial distribution of radiated energy \cite{richards2005fundamentals}.

In phased-array systems, \gls{tx} beamforming has traditionally been guided by the objective of maximizing the received \gls{snr} in a given direction, leading to the classical maximum-gain beamformer \cite{krim1996two}.
This design produces a highly directive beam that maximizes coherent array gain toward a single angle.

To achieve broader angular coverage, the \gls{tx} beam is typically steered over time to scan the spatial domain \cite{friedlander2012mimo}.
While this approach is simple and practical, it inherently lacks the ability to simultaneously illuminate an entire region of interest.
A widely adopted framework for addressing this problem is based on the \gls{bpm} objective, where the \gls{tx} beamformer is designed to approximate a desired spatial power distribution over a prescribed angular grid \cite{zhou1999pattern}. 

Within the \gls{bpm} literature, several formulations rely on least-squares criteria that match the complex-valued array pattern to a desired template, thereby implicitly enforcing phase alignment between the synthesized and reference patterns \cite{zhou1999pattern, shi2005new}.
Although such formulations lead to simpler optimization problems, the beampattern synthesis performance depends primarily on the \gls{tx} power distribution rather than the phases of the radiated field.
This observation has motivated magnitude-only \gls{bpm} formulations, in which the objective is to match the magnitude of the synthesized beampattern to a desired profile {\cite{wang2003optimal,fuchs2013shaped}}.

Moreover, in practical phased-array architectures, the \gls{tx} beamformer is often implemented using phase shifters, which impose a constant-modulus constraint on the beamforming weights.
This constraint arises naturally in high-power radar and wireless communication systems, where power-efficient and hardware-scalable implementations preclude arbitrary amplitude control across antenna elements \cite{herd2015evolution}.

As a result, constant-modulus \gls{bpm}-based \gls{tx} beamformer design has received considerable attention in recent years \cite{tranter2017fast,arora2021efficient, kilic_tsp}.
From an optimization perspective, the constant-modulus constraint and the magnitude-only \gls{bpm} objective render the design highly non-convex, making standard convex optimization techniques not directly applicable \cite{lebret2002antenna,fuchs2013application}.
Moreover, existing methods for constant-modulus magnitude-only \gls{bpm} \cite{tranter2017fast, arora2021efficient} lack convergence guarantees, where convergence refers to the convergence of the whole generated sequence to a critical point, leaving a notable theoretical gap.

In this paper, we address constant-modulus \gls{bpm} under a magnitude-only formulation and, to the best of our knowledge, propose the first algorithm whose whole generated sequence provably converges to a critical point of the resulting problem.
Numerical results demonstrate that the proposed approach consistently outperforms an alternative phase-aligned method proposed in \cite{tranter2017fast}.
Furthermore, despite the significantly reduced design flexibility, the achieved performance approaches that of the fully digital \gls{mimo} benchmark \cite{kilic_jsac}.



The rest of this paper is structured as follows.
Section~\ref{Sec:SystemModel} presents the system model, Section~\ref{Sec:DesignOptCriteria} defines the adopted design metrics and Section~\ref{Sec:ProposedMethodology} presents the proposed beamforming approach.
Numerical results are given in Section~\ref{Sec:NumericalResults} and concluding remarks are provided in Section~\ref{Sec:Conclusions}.

The following notational conventions are adopted in the paper.
{$\mathbb{C}^{M\times N}$ and $\mathbb{R}^{M\times N}$ denote the sets of $M \times N$ {complex and real matrices}, respectively.
$\mathbb{N}$ denotes the set of natural numbers (positive integers).}
Matrices and vectors are denoted by upper- and lower-case bold letters, respectively.
$x_i$ denotes the $i$-th element of a vector $\boldsymbol{x}$, $\boldsymbol{x}_j$ denotes the $j$-th column of a matrix $\boldsymbol{X}$, while $X_{ij}$ denotes the element in the $i$-th row and $j$-th column of $\boldsymbol{X}$.
$\Vert \boldsymbol{x} \Vert$ denotes the $\ell_2$-norm of $\boldsymbol{x}$.
The transpose, conjugate and conjugate-transpose (Hermitian) of $\boldsymbol{X}$ are denoted by $\boldsymbol{X}^T$, $\boldsymbol{X}^*$ and $\boldsymbol{X}^H$, respectively. 
$|c|$ is the modulus of $c\in \mathbb{C}$. $\odot$ denotes the element-wise product.
$\mathbb{E}[\cdot]$ denotes statistical expectation.

\section{System Model}
\label{Sec:SystemModel}
We consider a phased-array system with $M_T$ antennas.
The corresponding array response is characterized by the steering vector
$\boldsymbol{a}_T(\phi) \in \mathbb{C}^{M_T \times 1}$, 
where $\phi$ denotes the azimuth angle measured relative to the array boresight, which corresponds to $\phi = 0^\circ$. 
Throughout the paper, for ease of exposition, we consider a \gls{ula} with half-wavelength spacing, whose \gls{tx} steering vector is given by
\begin{equation}
    \label{Eqn:SteeringVecULA}
    \boldsymbol{a}_T(\phi)= [1~e^{j\pi \sin\phi}~\dots~e^{j(M_T-1) \pi \sin\phi }]^T.
\end{equation}

Let $\boldsymbol{x}(t) \in \mathbb{C}^{M_T \times 1}$ denote the \gls{tx} signal at time $t$.
Since we consider a phased-array system, the \gls{tx} array is limited to emitting scaled versions of a single waveform $s(t)$ from its antennas.
Then, we can write the \gls{tx} signal as
\begin{equation}
    \label{Eqn:PhasedWaveform}
    \boldsymbol{x}(t) = \boldsymbol{w}_T{s}(t),
\end{equation}
where $\boldsymbol{w}_T \in \mathbb{C}^{M_T \times 1}$ is the \gls{tx} beamformer vector.
The \gls{tx} beampattern, which characterizes the radiation intensity with respect to $\phi$, can be expressed as \cite{stoica2007probing}
\begin{equation}
    \label{Eqn:Beampattern}
    P({\phi}) = \mathbb{E}[|\boldsymbol{a}_T^H(\phi) \boldsymbol{x}(t)|^2] = |\boldsymbol{a}_T^H(\phi)\boldsymbol{w}_T|^{2},
\end{equation}
where we assume that $s(t)$ has unit average power, i.e., $\mathbb{E}[|s(t)|^2]=1$, without loss of generality \cite{kilic_tsp}.  

\begin{figure}[t]
    \centering
    \includegraphics[width=0.95\columnwidth]{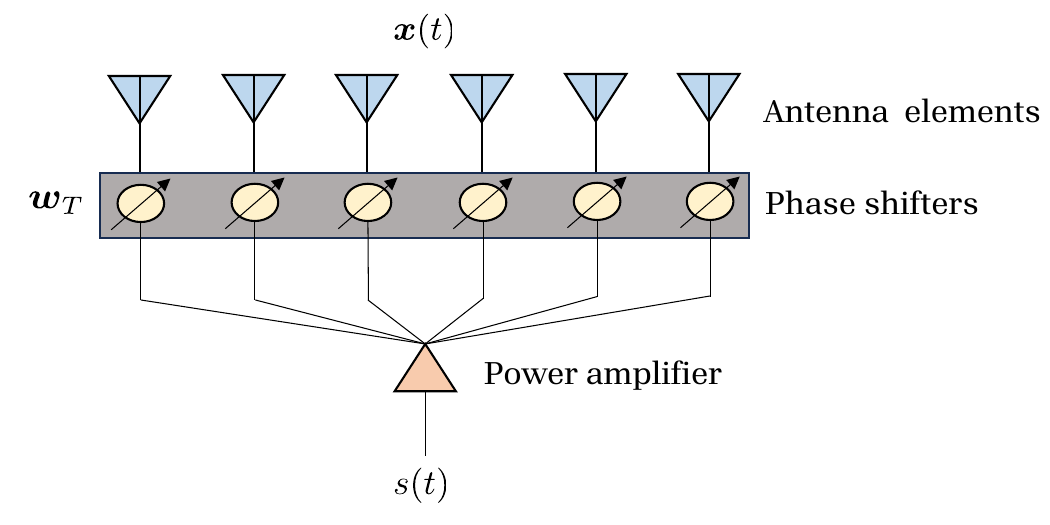}
    \caption{A simplified phased-array architecture for the implementation of the \gls{tx} beamformer $\boldsymbol{w}_T$.}
    \label{beamformer_phaseonly}
\end{figure}

In this paper, we propose a novel method for the design of $\boldsymbol{w}_T$. 
A simplified phased-array architecture for implementing $\boldsymbol{w}_T$ is illustrated in Fig.~\ref{beamformer_phaseonly}. 
In this configuration, $\boldsymbol{w}_T$ is realized solely through phase shifters, enforcing constant-modulus transmission across all antenna elements. 
The figure depicts a centralized high-power amplifier; alternatively, each antenna element may be equipped with its own lower-power amplifier \cite{herd2015evolution}.
Since $\boldsymbol{w}_T$ is constrained to have constant-modulus entries, the proposed design is compatible with both hardware architectures.

\section{Design Optimization Criteria}
\label{Sec:DesignOptCriteria}
As discussed in Section~\ref{Sec:Intro}, a commonly adopted approach for beampattern synthesis is based on the \gls{bpm} criterion. 
To formalize the \gls{bpm} objective, we define an angular grid $\Phi_g = \{ \bar{\phi}_i \}_{i=1}^{N_{\phi}}$ that spans the field of view, with $N_{\phi} \ge M_T$ denoting the grid size.
A standard approach to generate the angular grid is to uniformly sample the electrical angle domain $[-\pi, \pi)$ \cite{krim1996two}, i.e., the grid points are defined according to:
\begin{equation}
\label{Eqn:GridPointSelection}
\pi \sin \bar{\phi}_i = -\pi + \frac{2\pi (i-1)}{N_\phi}, \quad 1 \le i \le N_{\phi}. 
\end{equation}

The mainlobe region set $\Phi_m \subseteq \Phi_g$, assumed to be non-empty, identifies the angular directions of interest where targets are anticipated, and the sidelobe region set $\Phi_s$ is defined as its complement, i.e., $\Phi_s \coloneqq \Phi_g \setminus \Phi_m$.

Assuming that all directions in $\Phi_m$ are equally important, the desired beampattern is modeled as \cite{stoica2007probing}
\begin{equation}
    \label{Eqn:DesiredBeampatternDefn}
    b_i =
    \begin{cases}
        1, & \bar{\phi}_i \in \Phi_m, \\
        0, & \bar{\phi}_i \in \Phi_s. 
    \end{cases}
\end{equation}
In the perfect \gls{bpm} case, we would have 
\begin{equation}
    \label{Eqn:PerfectBPM}
     |\boldsymbol{a}_T^{H}(\bar{\phi}_i) \boldsymbol{{w}}_T| = b_i, 
\end{equation}
for all $1 \le i \le N_{\phi}$.  
However, the generated beampattern cannot perfectly match the desired beampattern in general \cite{kilic_tsp}. 

Moreover, the constant-modulus constraint implies that the following equality must hold:
\begin{equation}
    \label{Eqn:CMConstraint}
    | \boldsymbol{{w}}_T | = \boldsymbol{1}, 
\end{equation}
where $|\cdot|$ is the element-wise absolute value operator, and $\boldsymbol{1}$ denotes the all-ones vector. 

\section{Proposed Methodology}
\label{Sec:ProposedMethodology}
\subsection{Proposed Optimization Framework}
As discussed in Section~\ref{Sec:DesignOptCriteria}, we want to design $\boldsymbol{w}_T$ satisfying the constant-modulus constraint given in \eqref{Eqn:CMConstraint}, while also achieving good \gls{bpm} performance.
To formulate this objective, we first define the following array manifold matrix:
\begin{align}
    \label{Eq:D}
    \boldsymbol{D} \coloneqq \left[\boldsymbol{a}_T(\bar{\phi}_1)~ \boldsymbol{a}_T(\bar{\phi}_2)~\dots~\boldsymbol{a}_T(\bar{\phi}_{N_{\phi}})\right] \in \mathbb{C}^{M_T \times N_{\phi}},  
\end{align}
which enables us to rewrite the ideal \gls{bpm} case \eqref{Eqn:PerfectBPM} as 
\begin{equation}
        \label{Eqn:PerfectBPM2}
     |\boldsymbol{D}^{H}\boldsymbol{{w}}_T| = \boldsymbol{{b}}, 
\end{equation}
where 
\begin{equation}
    \label{Eqn:btildeDefn}
  \boldsymbol{{b}}  \coloneqq [b_1,\dots,b_{N_{\phi}}]^{T} \in \mathbb{R}^{N_{\phi} \times 1}. 
\end{equation}

To combine the \gls{bpm} objective with the constant-modulus constraint in \eqref{Eqn:CMConstraint}, we define the following non-convex sets 
\begin{align}
    \label{Eqn:SetC}
    &C = \left\{ \boldsymbol{u}\in \mathbb{C}^{M_T \times 1} :~ |\boldsymbol{u}| =  \boldsymbol{1}\right\},  \\
    \label{Eqn:SetQ}
    &Q = \left\{ \boldsymbol{v}\in \mathbb{C}^{N_{\phi} \times 1} :~ |\boldsymbol{v}| = \boldsymbol{{b}} \right\},   
\end{align}
and cast the following non-convex set-feasibility problem
\begin{equation}
    \label{Eqn:non-convexSetFeasibility}
    \mathrm{Find}~ \boldsymbol{w}_T \in C \quad\mathrm{s.t.}\quad \boldsymbol{D}^H \boldsymbol{w}_T \in Q, 
\end{equation}
where ${\boldsymbol{w}_T \in C}$ enforces the constant-modulus constraint \eqref{Eqn:CMConstraint}, while $\boldsymbol{D}^H \boldsymbol{w}_T \in Q$ is introduced for the \gls{bpm} objective \eqref{Eqn:PerfectBPM2}. 

From an optimization perspective, the constraint ${\boldsymbol{D}^H \boldsymbol{w}_T \in Q}$ introduces significant difficulties \cite{beck2017first}.
A common way to handle this constraint is via the decomposition method, i.e., introducing an additional variable $\boldsymbol{z}$ and rewriting \eqref{Eqn:non-convexSetFeasibility} as \cite{gibali2020non}:
\begin{equation}
    \label{Eqn:OptimizationMultiSet}
    \min_{\boldsymbol{w}_T, \boldsymbol{z}} \{ \delta_{C}(\boldsymbol{w}_T) + \delta_{Q}(\boldsymbol{z}) \} \mathrm{~s.t.~} \boldsymbol{{D}}^H\boldsymbol{w}_T = \boldsymbol{z}, 
\end{equation}
where $\delta_{\mathcal{X}}$ denotes the indicator function of a set $\mathcal{X}$, i.e., 
\begin{equation}
    \delta_{\mathcal{X}}(\boldsymbol{u}) \coloneqq 
    \begin{cases}
         0,~&\mathrm{if}~ \boldsymbol{u} \in \mathcal{X},\\
        +\infty,~ &\mathrm{otherwise}. 
    \end{cases}
\end{equation}
In \eqref{Eqn:OptimizationMultiSet}, the term $\delta_{Q}(\boldsymbol{z})$ together with the linear constraint ${\boldsymbol{D}^H\boldsymbol{w}_T = \boldsymbol{z}}$ enforces the perfect \gls{bpm} scenario.
However, as discussed in Section~\ref{Sec:DesignOptCriteria}, this is not a realistic goal; hence, we relax the constraint by reformulating \eqref{Eqn:OptimizationMultiSet} as \cite{gibali2020non}:
\begin{equation}
    \label{Eqn:OptimizationMultiSetPenalty}
    \min_{\boldsymbol{w}_T, \boldsymbol{z}} \left\{ \delta_{C}(\boldsymbol{w}_T) + \delta_{Q}(\boldsymbol{z}) + (\rho/2)\Vert \boldsymbol{{D}}^H\boldsymbol{w}_T - \boldsymbol{z}\Vert^2 \right\}, 
\end{equation}
where $\rho > 0$ is the penalization parameter. 

\subsection{Proposed Solution Method}
\label{Sec:CQ}
In this subsection, we develop an iterative algorithm to solve \eqref{Eqn:OptimizationMultiSetPenalty}. 
We first define the projector onto a set $\mathcal{X}$ as \cite{beck2017first}: 
\begin{equation}
    P_{\mathcal{X}}(\boldsymbol{u}) \coloneqq \argmin_{\boldsymbol{v}\in \mathcal{X}} \Vert \boldsymbol{u} - \boldsymbol{v} \Vert,   
\end{equation}
which is set-valued in general. 
For the non-convex sets $C$ \eqref{Eqn:SetC} and $Q$ \eqref{Eqn:SetQ}, we can explicitly compute an element of $P_C$ and $P_Q$ as~\cite{bauschke2002phase}
\begin{align}
    \label{Eqn:PC_computation}
    & P_C(\boldsymbol{u}) \ni \mathrm{sgn}(\boldsymbol{u}), \\
    \label{Eqn:PQ_computation}
    & P_Q(\boldsymbol{v}) \ni \mathrm{sgn}(\boldsymbol{v}) \odot \boldsymbol{b},
\end{align}
where $\mathrm{sgn}$ acts element-wise and is defined by
$\mathrm{sgn}(u) = u/|u|$ for $u \neq 0$ and
$\mathrm{sgn}(0) = 1$ \cite{luke2019optimization}.


Let $k \ge 1$ denote the iteration index. 
Given $\boldsymbol{w}_T^{k-1}$, a minimizer of \eqref{Eqn:OptimizationMultiSetPenalty} with respect to $\boldsymbol{z}$ can be obtained in closed form as \cite{luke2019optimization}: 
\begin{equation}
    \label{Eqn:Update_z}
    \boldsymbol{z}^{k} \in P_{Q}(\boldsymbol{{D}}^H\boldsymbol{w}_T^{k-1}).
\end{equation}
On the other hand, given $\boldsymbol{z}^{k}$, \eqref{Eqn:OptimizationMultiSetPenalty} does not admit a closed-form solution in general. 
Therefore, we update $\boldsymbol{w}_T^k$ using projected gradient descent \cite{beck2017first}.
Accordingly, we define:
\begin{equation}
    H(\boldsymbol{w}_T, \boldsymbol{z}) \coloneqq  (\rho/2)\Vert \boldsymbol{{D}}^H\boldsymbol{w}_T - \boldsymbol{z}\Vert^2,
\end{equation}
which denotes the penalization term in \eqref{Eqn:OptimizationMultiSetPenalty}, whose gradient with respect to $\boldsymbol{w}_T$ can be written as: 
\begin{equation}
    \label{Eqn:Hpartial_wt}
    \nabla_{\boldsymbol{w}_T} H(\boldsymbol{w}_T, \boldsymbol{z}) = \rho \boldsymbol{{D}} ( \boldsymbol{{D}}^H\boldsymbol{w}_T - \boldsymbol{z}). 
\end{equation}
Therefore, we update $\boldsymbol{w}_T^k$ as:
\begin{equation}
    \label{Eqn:CQ_wUpdate_}
    \boldsymbol{w}_T^{k}  \in P_{C}\left(\boldsymbol{w}_T^{k-1} - (1/\gamma)\nabla_{\boldsymbol{w}_T} H(\boldsymbol{w}_T^{k-1}, \boldsymbol{z}^{k})\right),
\end{equation}
where $1/\gamma$ is the step size of the projected gradient descent iterations.
By substituting \eqref{Eqn:Update_z} and \eqref{Eqn:Hpartial_wt} into \eqref{Eqn:CQ_wUpdate_}, we obtain:
\begin{equation}
    \label{Eqn:CQ_wUpdate}
    \boldsymbol{w}_T^{k}  \in P_{C}\left(\boldsymbol{w}_T^{k-1} - \Bar{\gamma} \boldsymbol{{D}} \left( \boldsymbol{{D}}^H\boldsymbol{w}_T^{k-1} - P_{Q}(\boldsymbol{{D}}^H\boldsymbol{w}_T^{k-1})\right) \right),
\end{equation}
which corresponds to the non-convex variant of the CQ algorithm, 
with $\Bar{\gamma} \coloneqq \rho/\gamma < 1/ \lambda_\mathrm{max}(\boldsymbol{D}\boldsymbol{D}^H)$ denoting its effective step size \cite{gibali2020non, byrne2003unified}, where $\lambda_\mathrm{max}$ denotes the maximum eigenvalue.
We summarize the resulting solution procedure in Algorithm~\ref{Algo:CQ}.
In terms of computational complexity, the per-iteration cost of Algorithm~\ref{Algo:CQ} is dominated by the matrix-vector products with $\boldsymbol{D}^H$ and $\boldsymbol{D}$, i.e., $O(M_T N_{\phi})$.

As demonstrated in the Appendix, Algorithm~\ref{Algo:CQ} is provably convergent in the following sense.
Let $\{ \boldsymbol{w}_T^k, \boldsymbol{z}^k \}_{k \in \mathbb{N}}$ be a sequence generated by the algorithm.
Then, the sequence $\{ \boldsymbol{w}_T^k \}_{k \in \mathbb{N}}$ globally (i.e., for any initialization) converges to some $\boldsymbol{w}_T^\infty$ such that $( \boldsymbol{w}_T^\infty, \boldsymbol{z}^\infty )$ is a critical point of the objective function of \eqref{Eqn:OptimizationMultiSetPenalty} with $\boldsymbol{z}^\infty$ denoting any accumulation point of $\{ \boldsymbol{z}^k \}_{k \in \mathbb{N}}$.

\begin{algorithm}[t]
\caption{CQ method to solve 
\eqref{Eqn:OptimizationMultiSetPenalty}}
\begin{algorithmic}[1] 
\label{Algo:CQ}
    \renewcommand{\algorithmicrequire}{\textbf{Input:}}
    \renewcommand{\algorithmicensure}{\textbf{Output:}}
    \REQUIRE $\boldsymbol{{D}}, \boldsymbol{{b}}$
\ENSURE $\boldsymbol{w}_T^\star$ 
    \STATE {Initialize} $\boldsymbol{{w}}_T^0 \in \mathbb{C}^{M_T \times 1}$ and choose $\Bar{\gamma} < 1/ \lambda_\mathrm{max}(\boldsymbol{D}\boldsymbol{D}^H)$
    \FOR{$k=1,2,\dots$}
    \STATE Update $\boldsymbol{z}^{k}$ according to \eqref{Eqn:Update_z} 
    \STATE Update $\boldsymbol{w}_T^{k}$ according to \eqref{Eqn:CQ_wUpdate}
    \ENDFOR
    \STATE Return $\boldsymbol{w}_T^{\star} \coloneqq \boldsymbol{w}_T^{k}$
\end{algorithmic} 
\end{algorithm}

\section{Numerical Results}
\label{Sec:NumericalResults}

\begin{figure*}[t]
    \centering
    \begin{subfigure}[t]{\figWidth cm}
        \includegraphics[width=\figWidth cm]{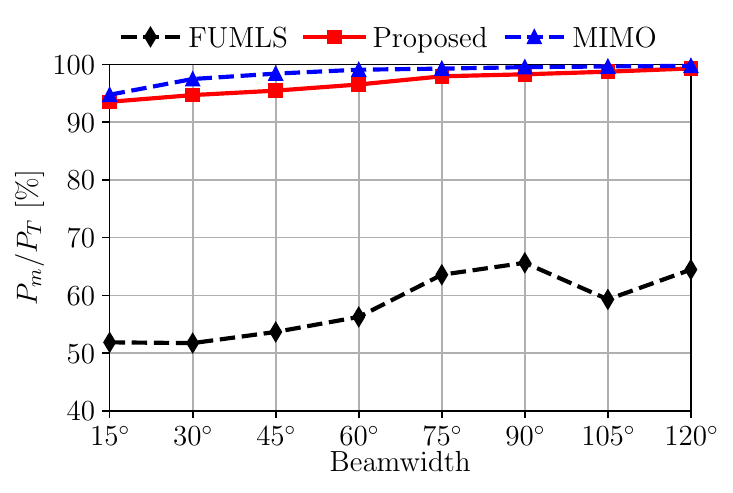}
        \subcaption{Power in the mainlobe region.}
        \label{bp_bwPA}
    \end{subfigure}%
    \begin{subfigure}[t]{\figWidth cm}
        \includegraphics[width=\figWidth cm]{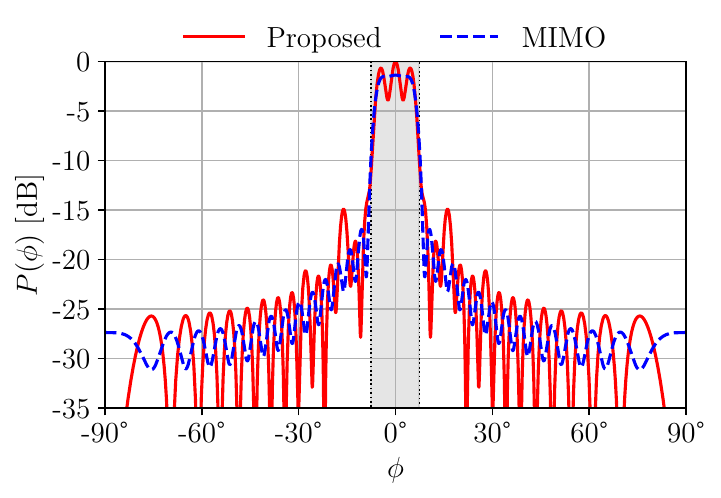}
        \subcaption{\gls{tx} beampattern  ($15^{\circ}$ beamwidth).}
        \label{synthesized_beampatterns_15}
    \end{subfigure}%
    \begin{subfigure}[t]{\figWidth cm}
        \includegraphics[width=\figWidth cm]{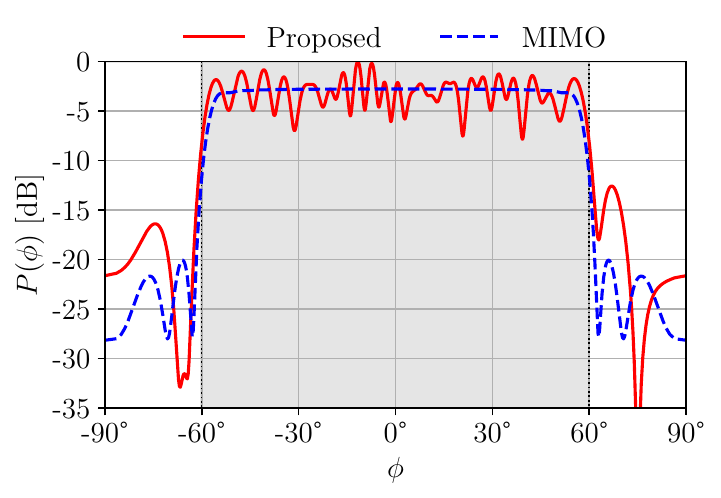}
        \subcaption{\gls{tx} beampattern ($120^{\circ}$ beamwidth).}
        \label{synthesized_beampatterns_120}
    \end{subfigure}%
    \caption{Synthesized beampattern quality for different beamwidths with the mainlobe center fixed at $0^\circ$.}
    \label{synthesized_beampatterns}
\end{figure*}

\subsection{Considered Simulation Scenarios and Performance Metrics}
To assess the quality of the synthesized beampatterns, we first consider a single-mainlobe scenario with varying desired beamwidths in Section~\ref{Subsec:ChangingBW}.
In Section~\ref{Subsec:ChangingDOA}, we examine a two-mainlobe scenario in which one mainlobe remains fixed while the direction of the other varies.
In these sections, we consider a \gls{ula} with $M_T=32$ antenna elements and set the number of angular grid points to $N_{\phi}=1024$.
As a performance metric, we compute the fraction of the total
\gls{tx} power allocated to the mainlobes, denoted by $P_m/P_T$ \cite{globecom_bk}.


Throughout this section, Algorithm~\ref{Algo:CQ} is referred to as the proposed method, with the step size set to ${\Bar{\gamma}=1/ \lambda_\mathrm{max}(\boldsymbol{D}\boldsymbol{D}^H)-10^{-12}}$ to satisfy the step-size condition stated therein. 
The algorithm is terminated after 1000 iterations.
For initialization, we set $\boldsymbol{w}_T^0 = \mathrm{sgn}\big(\boldsymbol{D}\boldsymbol{{b}}\big)$ \cite{kilic_tsp}.

For comparison, we include the phase-aligned \gls{fumls} method proposed in \cite[Alg. 1]{tranter2017fast} to illustrate the gain of the magnitude-only formulation over the phase-aligned one.
The magnitude-only methods in \cite[Alg. 3]{tranter2017fast} and \cite{arora2021efficient} yield beampatterns similar to those of the proposed method in our simulations and are therefore omitted; the advantage of the proposed method over them lies in its convergence guarantee.
As a benchmark, we consider the \gls{mimo} beamforming design method in \cite{kilic_jsac}.
We note that \gls{mimo} architectures possess more degrees of freedom and are expected to achieve superior performance.
Therefore, we include these results solely for reference rather than as a competing method.


For visualization, we present normalized synthesized beampatterns for the proposed method and the \gls{mimo} benchmark for representative scenarios, where each beampattern is normalized by the maximum beampattern value among the methods shown for that scenario.
\gls{fumls} is omitted from these plots as it performs considerably worse than the proposed method in all cases.

\subsection{Impact of Mainlobe Beamwidth}
\label{Subsec:ChangingBW}
We perform numerical experiments for target beamwidths ranging from $15^{\circ}$ to $120^{\circ}$ in $15^{\circ}$ increments, with the mainlobe center fixed at $0^{\circ}$.
Fig.~\ref{bp_bwPA} illustrates the variation of $P_m/P_T$ as a function of the beamwidth.
Among the phased-array designs, the proposed method consistently outperforms the \gls{fumls} approach, allocating the available \gls{tx} power much more efficiently toward the mainlobe region.

For all beamwidths, the proposed method directs more than $93.5\%$ of the total power toward the mainlobe, with an average of approximately $97\%$.
This performance is close to that of the \gls{mimo} benchmark, which achieves about $98.5\%$ on average.
In contrast, \gls{fumls} allocates only around $58\%$ of the total power to the mainlobe region on average, which is significantly worse than the proposed method.

Figs.~\ref{synthesized_beampatterns_15} and \ref{synthesized_beampatterns_120} visualize the synthesized beampatterns for beamwidths of $15^{\circ}$ and $120^{\circ}$ obtained by the proposed method and the \gls{mimo} benchmark.
From the figures, we observe that the proposed method successfully conforms to the desired mainlobe region.
Compared with the \gls{mimo} reference, the proposed method exhibits higher sidelobe levels and increased ripple across the mainlobe region. 

\subsection{Effect of the Mainlobe Direction in the Two-Mainlobe Case}
\label{Subsec:ChangingDOA}
\begin{figure*}[t]
    \centering
    \begin{subfigure}[t]{\figWidth cm}
        \includegraphics[width=\figWidth cm]{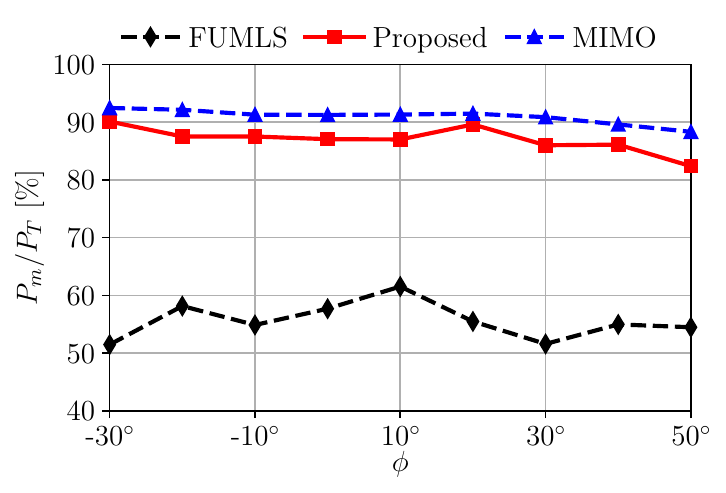}
        \subcaption{Power in the mainlobe region.}
        \label{bp_doaPA}
    \end{subfigure}%
    \begin{subfigure}[t]{\figWidth cm}
        \includegraphics[width=\figWidth cm]{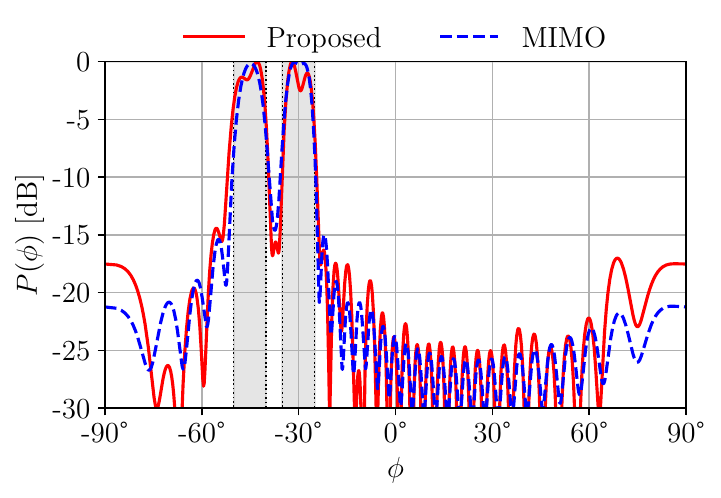}
        \subcaption{\gls{tx} beampattern ($\phi = -30^\circ$).}
        \label{synthesized_beampatterns_doa_m30}
    \end{subfigure}%
    \begin{subfigure}[t]{\figWidth cm}
        \includegraphics[width=\figWidth cm]{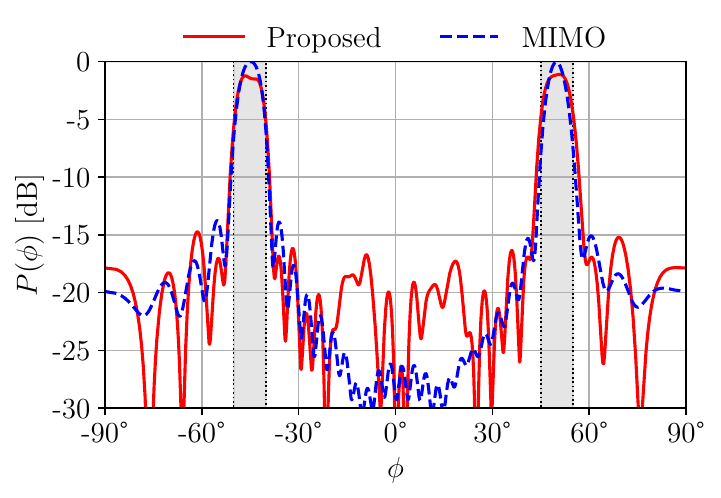}
        \subcaption{\gls{tx} beampattern ($\phi = 50^\circ$).}
        \label{synthesized_beampatterns_doa_50}
    \end{subfigure}%
\caption{The quality of synthesized beampatterns for different scanning mainlobe directions $\phi$, with an additional mainlobe fixed at $-45^\circ$. The desired beamwidth for both mainlobes is $10^\circ$.}
    \label{synthesized_beampatterns_doa}
\end{figure*}
We evaluate the performance of the synthesized beampatterns in a two-mainlobe scenario, with one mainlobe fixed at $-45^{\circ}$ and the other sweeping from $\phi = -30^{\circ}$ to $\phi = 50^{\circ}$ in increments of $10^{\circ}$.
The desired beamwidth is set to $10^{\circ}$ for both mainlobes.

Fig.~\ref{bp_doaPA} illustrates the fraction of total \gls{tx} power, $P_m/P_T$, allocated to the mainlobes as a function of the scanning mainlobe direction.
Across all scanning directions, the proposed method on average allocates about $87\%$ of the total power to the mainlobe regions. 
This is close to the \gls{mimo} benchmark, which achieves approximately $91\%$ on average, whereas \gls{fumls} allocates only around $56\%$ on average.
As expected, the \gls{mimo} reference yields the highest power concentration, but the proposed method achieves a fairly similar result.

Figs.~\ref{synthesized_beampatterns_doa_m30} and \ref{synthesized_beampatterns_doa_50} show the corresponding synthesized beampatterns for representative scanning directions.
The proposed method successfully forms both mainlobes according to the desired specifications; however, compared with the \gls{mimo} reference, it exhibits generally higher sidelobe levels and increased ripple within the mainlobe regions.


\section{Conclusions}
\label{Sec:Conclusions}
We study constant-modulus \gls{tx} beampattern matching under a magnitude-only formulation for phased-array systems.
By reformulating it as a non-convex set-feasibility problem, we develop a CQ-based algorithm whose whole generated sequence provably converges to a critical point and which, to the best of our knowledge, is the first method to provide such a guarantee for this problem.
Numerical results show that the proposed method consistently outperforms a phase-aligned phased-array baseline in terms of mainlobe power concentration, while achieving performance close to that of a fully digital \gls{mimo} benchmark.
These results demonstrate that the proposed approach is an effective solution for magnitude-only beampattern synthesis under constant-modulus constraints.

\appendix
We first define the objective function of \eqref{Eqn:OptimizationMultiSetPenalty} as: 
\begin{equation}
    \label{Eqn:OptimizationMultiSetPenalty_objective}
    G(\boldsymbol{w}_T, \boldsymbol{z}) \coloneqq  \delta_{C}(\boldsymbol{w}_T) + \delta_{Q}(\boldsymbol{z}) + H(\boldsymbol{w}_T, \boldsymbol{z}). 
\end{equation}
Then, we state the following theorem, adapted from \cite[Thm. 7.2]{sabach2018smoothing} and \cite[Prop. 5]{gibali2020non}: 
\begin{theorem}[Global Convergence of the Non-Convex CQ Method]
\label{Thm:ConvergencePG}
Let $\{ \boldsymbol{w}_T^k, \boldsymbol{z}^k \}_{k \in \mathbb{N}}$ be a bounded sequence generated by the CQ method in Algorithm~\ref{Algo:CQ} to minimize $G$ in \eqref{Eqn:OptimizationMultiSetPenalty_objective}. If $G$ is semi-algebraic, then  $\{ \boldsymbol{w}_T^k \}_{k \in \mathbb{N}}$ globally converges to some $\boldsymbol{w}_T^\infty$ such that for any accumulation point $\boldsymbol{z}^\infty$ of the sequence $\{\boldsymbol{z}^k \}_{k \in \mathbb{N}}$, $( \boldsymbol{w}_T^\infty, \boldsymbol{z}^\infty )$ is a critical point of $G$. 
\end{theorem}

To establish the convergence of Algorithm~\ref{Algo:CQ}, it is sufficient to verify the assumptions required by Theorem~\ref{Thm:ConvergencePG}.
We begin with the semi-algebraicity requirement, i.e., the function $G$ defined in \eqref{Eqn:OptimizationMultiSetPenalty_objective} must be semi-algebraic.
Recall that semi-algebraic sets are those that can be described by a finite number of polynomial equalities and inequalities \cite[Def.~3.1]{attouch2013convergence}.
The semi-algebraicity of the sets $C$ and $Q$ has been established in several works, see, e.g., \cite{hesse2015proximal, luke2019optimization}.
Moreover, it is known that the indicator function of a semi-algebraic set is itself semi-algebraic \cite[Sec.~4.3]{attouch2010proximal}, implying that $\delta_C$ and $\delta_Q$ in \eqref{Eqn:OptimizationMultiSetPenalty_objective} are semi-algebraic.
Since $H$ is polynomial, it is also semi-algebraic.
Finally, since the sum of semi-algebraic functions is semi-algebraic \cite{attouch2010proximal}, we conclude that $G$ is semi-algebraic.

Next, the sequence $\{ \boldsymbol{w}_T^k, \boldsymbol{z}^k \}_{k \in \mathbb{N}}$ generated by Algorithm~\ref{Algo:CQ} must be bounded.
This condition is automatically satisfied here since $\{ \boldsymbol{w}_T^k\}_{k \in \mathbb{N}}$ and $\{ \boldsymbol{z}^k\}_{k \in \mathbb{N}}$ remain in the sets $C$ and $Q$, respectively, and both sets are bounded by construction, ensuring that the full sequence $\{ \boldsymbol{w}_T^k, \boldsymbol{z}^k \}_{k \in \mathbb{N}}$ is bounded.
Therefore, by Theorem~\ref{Thm:ConvergencePG}, we conclude that Algorithm~\ref{Algo:CQ} is provably convergent.

\bibliographystyle{IEEEtran}
\bibliography{utils/ieeeTran_bibliography_isac}

\begin{thebibliography}{10}
\providecommand{\url}[1]{#1}
\csname url@samestyle\endcsname
\providecommand{\newblock}{\relax}
\providecommand{\bibinfo}[2]{#2}
\providecommand{\BIBentrySTDinterwordspacing}{\spaceskip=0pt\relax}
\providecommand{\BIBentryALTinterwordstretchfactor}{4}
\providecommand{\BIBentryALTinterwordspacing}{\spaceskip=\fontdimen2\font plus
\BIBentryALTinterwordstretchfactor\fontdimen3\font minus \fontdimen4\font\relax}
\providecommand{\BIBforeignlanguage}[2]{{%
\expandafter\ifx\csname l@#1\endcsname\relax
\typeout{** WARNING: IEEEtran.bst: No hyphenation pattern has been}%
\typeout{** loaded for the language `#1'. Using the pattern for}%
\typeout{** the default language instead.}%
\else
\language=\csname l@#1\endcsname
\fi
#2}}
\providecommand{\BIBdecl}{\relax}
\BIBdecl

\bibitem{richards2005fundamentals}
M.~A. Richards, \emph{Fundamentals of Radar Signal Processing}.\hskip 1em plus 0.5em minus 0.4em\relax New York, NY, USA: McGraw-Hill, 2005.

\bibitem{krim1996two}
H.~Krim and M.~Viberg, ``Two decades of array signal processing research: the parametric approach,'' \emph{IEEE Signal Process. Mag.}, vol.~13, no.~4, pp. 67--94, 1996.

\bibitem{friedlander2012mimo}
B.~Friedlander, ``On transmit beamforming for {MIMO} radar,'' \emph{IEEE Trans. Aerosp. Electron. Syst.}, vol.~48, no.~4, pp. 3376--3388, Oct. 2012.

\bibitem{zhou1999pattern}
P.~Y. Zhou and M.~Ingram, ``Pattern synthesis for arbitrary arrays using an adaptive array method,'' \emph{IEEE Trans. Antennas Propag.}, vol.~47, no.~5, pp. 862--869, May 1999.

\bibitem{shi2005new}
Z.~Shi and Z.~Feng, ``A new array pattern synthesis algorithm using the two-step least-squares method,'' \emph{IEEE Signal Process. Lett.}, vol.~12, no.~3, pp. 250--253, Mar. 2005.

\bibitem{wang2003optimal}
F.~Wang, V.~Balakrishnan, P.~Zhou, J.~Chen, R.~Yang, and C.~Frank, ``Optimal array pattern synthesis using semidefinite programming,'' \emph{IEEE Trans. Signal Process.}, vol.~51, no.~5, pp. 1172--1183, May 2003.

\bibitem{fuchs2013shaped}
B.~Fuchs, A.~Skrivervik, and J.~R. Mosig, ``Shaped beam synthesis of arrays via sequential convex optimizations,'' \emph{IEEE Antennas Wireless Propag. Lett.}, vol.~12, pp. 1049--1052, 2013.

\bibitem{herd2015evolution}
J.~S. Herd and M.~D. Conway, ``The evolution to modern phased array architectures,'' \emph{Proc. IEEE}, vol. 104, no.~3, pp. 519--529, 2016.

\bibitem{tranter2017fast}
J.~Tranter, N.~D. Sidiropoulos, X.~Fu, and A.~Swami, ``Fast unit-modulus least squares with applications in beamforming,'' \emph{IEEE Trans. Signal Process.}, vol.~65, no.~11, pp. 2875--2887, 2017.

\bibitem{arora2021efficient}
A.~Arora, C.~G. Tsinos, M.~R.~B. Shankar, S.~Chatzinotas, and B.~Ottersten, ``Efficient algorithms for constant-modulus analog beamforming,'' \emph{IEEE Trans. Signal Process.}, vol.~70, pp. 756--771, 2022.

\bibitem{kilic_tsp}
B.~Kilic, K.~Turbic, and S.~Sta{\'n}czak, ``Transmit beamformer design for beampattern synthesis in phased-array radar systems,'' \emph{arXiv preprint arXiv:2608.21197}, 2026.

\bibitem{lebret2002antenna}
H.~Lebret and S.~Boyd, ``Antenna array pattern synthesis via convex optimization,'' \emph{IEEE Trans. Signal Process.}, vol.~45, no.~3, pp. 526--532, Mar. 1997.

\bibitem{fuchs2013application}
B.~Fuchs, ``Application of convex relaxation to array synthesis problems,'' \emph{IEEE Trans. Antennas Propag.}, vol.~62, no.~2, pp. 634--640, Feb. 2014.

\bibitem{kilic_jsac}
B.~Kilic, K.~Turbic, and S.~Sta{\'n}czak, ``Waveform design for simultaneous {MIMO} radar sensing and multi-user communication,'' \emph{IEEE J. Sel. Areas Commun.}, vol.~44, pp. 263--277, 2026.

\bibitem{stoica2007probing}
P.~Stoica, J.~Li, and Y.~Xie, ``On probing signal design for {MIMO} radar,'' \emph{IEEE Trans. Signal Process.}, vol.~55, no.~8, pp. 4151--4161, Aug. 2007.

\bibitem{beck2017first}
A.~Beck, \emph{First-Order Methods in Optimization}.\hskip 1em plus 0.5em minus 0.4em\relax Philadelphia, PA, USA: SIAM, 2017.

\bibitem{gibali2020non}
A.~Gibali, S.~Sabach, and S.~Voldman, ``Non-convex split feasibility problems: models, algorithms and theory,'' \emph{Open J. Math. Optim.}, vol.~1, no.~1, pp. 1--15, 2020.

\bibitem{bauschke2002phase}
H.~H. Bauschke, P.~L. Combettes, and D.~R. Luke, ``Phase retrieval, error reduction algorithm, and {F}ienup variants: a view from convex optimization,'' \emph{J. Opt. Soc. Am. A}, vol.~19, no.~7, pp. 1334--1345, Jul. 2002.

\bibitem{luke2019optimization}
D.~R. Luke, S.~Sabach, and M.~Teboulle, ``Optimization on spheres: models and proximal algorithms with computational performance comparisons,'' \emph{SIAM J. Math. Data Sci.}, vol.~1, no.~3, pp. 408--445, 2019.

\bibitem{byrne2003unified}
C.~Byrne, ``A unified treatment of some iterative algorithms in signal processing and image reconstruction,'' \emph{Inverse Problems}, vol.~20, no.~1, pp. 103--120, 2004.

\bibitem{globecom_bk}
B.~Kilic, K.~Turbic, M.~Kasparick, and S.~Sta{\'n}czak, ``Beampattern synthesis with a computationally efficient matrix nearness approach,'' in \emph{Proc. IEEE Global Commun. Conf. (GLOBECOM) Workshops}, Cape Town, South Africa, Dec. 2024.

\bibitem{sabach2018smoothing}
S.~Sabach, M.~Teboulle, and S.~Voldman, ``A smoothing alternating minimization-based algorithm for clustering with sum-min of {Euclidean} norms,'' \emph{Pure Appl. Funct. Anal.}, vol.~3, no.~4, pp. 653--679, 2018.

\bibitem{attouch2013convergence}
H.~Attouch, J.~Bolte, and B.~F. Svaiter, ``Convergence of descent methods for semi-algebraic and tame problems: proximal algorithms, forward--backward splitting, and regularized {Gauss--Seidel} methods,'' \emph{Math. Program.}, vol. 137, pp. 91--129, 2013.

\bibitem{hesse2015proximal}
R.~Hesse, D.~R. Luke, S.~Sabach, and M.~K. Tam, ``Proximal heterogeneous block implicit-explicit method and application to blind ptychographic diffraction imaging,'' \emph{SIAM J. Imag. Sci.}, vol.~8, no.~1, pp. 426--457, 2015.

\bibitem{attouch2010proximal}
H.~Attouch, J.~Bolte, P.~Redont, and A.~Soubeyran, ``Proximal alternating minimization and projection methods for nonconvex problems: An approach based on the {Kurdyka-{\L}ojasiewicz} inequality,'' \emph{Math. Oper. Res.}, vol.~35, no.~2, pp. 438--457, May 2010.

\end{thebibliography}

\end{document}